\documentclass[aps,prb,twocolumn,amsmath,amssymb,nolongbibliography,floatfix]{revtex4-2}
\usepackage{graphicx,booktabs,bm,microtype,xcolor}
\usepackage[colorlinks=true,allcolors=blue!55!black]{hyperref}
\DeclareMathAlphabet{\gcal}{OMS}{cmsy}{m}{n}
\newcommand{\trans}{\gcal T}
\newcommand{\myG}{\gcal G}
\newcommand{\Lfn}[1]{\gcal L^{(#1)}}
\newcommand{\Var}{\operatorname{Var}}
\newcommand{\Cov}{\operatorname{Cov}}
\newcommand{\Tr}{\operatorname{Tr}}

\newcommand{\Le}{L_{\rm e}}

\newcommand{\FI}{\mathcal I}

\graphicspath{{Figures/}}
\begin{document}
\title{Information and Sensitivity Bounds in Nanoscale Electron Transport}
\author{Makayla Dudley}
\author{Justin P. Bergfield}
\affiliation{Department of Physics, Illinois State University, Normal, Illinois 61790, USA}
\date{December 30, 2026}

\begin{abstract}
The energy distribution of electrons transmitted
through a nanoscale conductor contains information
about its electronic structure.
We investigate how much of this information is
accessible through measurements of the electrical
and thermal transport coefficients.
To this end, we introduce a normalized transport-energy
distribution and establish general bounds on the
sensitivities of its moments to variations in
junction parameters in terms of the Fisher
information of the distribution.
Using a model of electron transport through molecular
junctions derived from many-body theory, we find
that the thermopower can remain nearly insensitive
to electrode coupling even in the vicinity of a
transmission node, where the Wiedemann--Franz law
is substantially violated.
The relative insensitivity of a transport
coefficient to one junction parameter can,
in turn, facilitate the determination of another.
We exploit this property to establish a criterion
for excluding microscopic models of quantum
transport from measurements of conductance and
thermopower without precise knowledge of the
molecule--electrode coupling or an assumed
distribution of junction configurations.
As an application, we consider experimental
measurements on monolayers of para- and meta-linked
oligo(phenylene ethynylene).
\end{abstract}

\maketitle

Consider two macroscopic electrodes bridged by a nanoscale
conductor.
In equilibrium, the electron gas in each electrode is in
the state of maximum entropy consistent with its mean
energy and particle number.
The conductor acts as an energy filter, preferentially
transmitting electrons of certain energies.
The distribution of transmitted energies thus contains
information about the electronic structure of the conductor.

In a molecular junction, for example, destructive quantum
interference can give rise to transmission nodes, i.e.,
energies at which the transmission probability vanishes.\cite{sautet1988electronic,solomon2008understanding,markussen2010relation,guedon2012observation,lambert2015basic,li2019gate}
A junction with a node at the chemical potential $\mu$ can
nevertheless have precisely the same electrical conductance
and thermopower at a given finite temperature as one with
an energy-independent transmission probability.
How much can we learn about a quantum system from the
electrons that traverse it?
How much of this information survives the averaging
inherent in a macroscopic transport measurement?

In linear response, the conductance $G$ is proportional
to the thermally averaged transmission probability,
whereas the thermopower $S$ is proportional to the mean
energy of the transmitted electrons relative to $\mu$.
If the transmission spectrum is symmetric about $\mu$,
replacing it by its thermal average leaves both $G$ and $S$ unchanged, since $S$ vanishes in either case.
A small rigid displacement of the spectrum, however,
can produce a finite thermopower in the junction with a node with no first-order change in $G$.

Thermopower measurements on molecular
junctions\cite{reddy2007thermoelectricity,rincon2016thermopower,cui2017perspective,wang2020thermal}
have revealed signatures of quantum
interference,\cite{miao2018influence,vanderpoel2024mechanoelectric}
although $S$ alone may fail to distinguish junctions with
and without a node at room temperature.\cite{simine2015can}
Information about level alignment, electrode coupling,
and quantum interference has been obtained from conductance
histograms\cite{reuter2012signatures,williams2013level,quan2015quantitative}
and from correlations\cite{tschudi2016estimating,bergfield2024identifying}
between $G$ and $S$ measured simultaneously.\cite{widawsky2011simultaneous,guo2013single,dekkiche2020electronic,hamill2021multivariate,gemma2023full}

The molecule--electrode coupling varies between
realizations of a junction\cite{xu2003measurement,malen2009nature,dubi2013origin,evers2020advances}
and can strongly affect $G$ while leaving $S$ nearly
unchanged.\cite{tschudi2016estimating}
Away from molecular resonances this behavior is readily
understood from the Mott relation,\cite{cutler1969observation,jonson1980mott,Paulsson03b}
since a change in coupling that simply rescales the
transmission leaves its logarithmic energy derivative
unchanged.
Changes in contact geometry that alter the shape of the
spectrum near $\mu$, however, can affect $S$ more strongly
than $G$.\cite{quek2011thermopower,hurtado2026probing}

At a transmission node the logarithmic derivative diverges
and thermal averaging becomes essential even at low
temperatures.\cite{nakanishi2007thermopower,bergfield2009thermoelectric,bergfield2010giant}
Suppression of transmission near $\mu$ broadens the
distribution of transmitted energies and can give rise to
substantial violations of the Wiedemann--Franz
law.\cite{vavilov2005failure,kubala2008violation,bergfield2009thermoelectric,karki2020wiedemann}
Whether the thermopower remains insensitive to electrode
coupling under these circumstances is less clear.

Here we introduce a normalized transport-energy distribution
which allows for a unified statistical description
of electrical and thermal transport in the linear
response regime.
The electrical conductance is proportional to the
normalization integral, whereas the thermopower and
electronic Lorenz number are proportional to the
mean and variance, respectively, of the transmitted
electron energies measured relative to the chemical
potential.
Expressing the responses of the moments of the
transport-energy distribution to variations in junction
parameters in terms of covariances with the
fractional spectral response, we establish general
sensitivity bounds involving the Fisher information
of the transport-energy distribution.
These bounds provide a means of quantifying the
extent to which changes in the electronic structure
of a junction are reflected in its transport
properties.

These bounds can also be used to exclude microscopic models
of transport on the basis of experimental
measurements, even when some of the parameters
entering the model are poorly known.
In particular, we show how the relative insensitivity
of the thermopower to molecule--electrode coupling
can be exploited to distinguish between junctions
with and without quantum interference features
in their transmission spectra.

We illustrate these results using a model
of molecular transport derived from many-body
theory in which transport is dominated by the
frontier electron-removal and electron-addition
transitions.
We find that the thermopower can remain nearly
independent of electrode coupling even in the
vicinity of a transmission node, where the
electronic Lorenz number can reach 4.2 times its
Wiedemann--Franz value.\cite{bergfield2009thermoelectric,bergfield2010giant}
We apply the resulting sensitivity bounds to
the interpretation of experimental measurements
of the conductance and thermopower of para- and
meta-linked oligo(phenylene ethynylene)
junctions.\cite{miao2018influence}

\section{Transport Distribution and Sensitivity Bounds}
\label{sec:theory}

We consider coherent elastic electronic transport
through a nanoscale system coupled to two macroscopic
electrodes.
The junction is characterized by parameters
$\mathbf X=(X_1,\ldots,X_n)$, which may include
molecular level alignment, electrode coupling,
and contact geometry.
In the linear-response regime, the electrical
and thermal transport coefficients are determined
by the transport moments\cite{buttiker1986four,sivan1986multichannel,butcher1990thermal}
\begin{equation}
\Lfn{n}=
\int dE\,(E-\mu)^n
\trans(E;\mathbf X)
\left(-\frac{\partial f_0}{\partial E}\right),
\label{eq:onsager}
\end{equation}
where $\trans(E;\mathbf X)$ is the electronic
transmission function and
$f_0(E)=[\exp((E-\mu)/k_BT_0)+1]^{-1}$
is the equilibrium Fermi--Dirac distribution
at chemical potential $\mu$ and temperature $T_0$.
We assume spin-independent transmission,
with spin degeneracy included in the prefactors.

The electrical conductance is
$G=G_0\Lfn{0}$, where $G_0=2e^2/h$ is the
conductance quantum and $e>0$ is the elementary
charge.
The transmission describes propagation through
the junction, while $-\partial_E f_0$ selects
the thermally active energies near $\mu$.
Their product is non-negative and defines the
normalized \emph{transport-energy distribution}
\begin{equation}
p(E;\mathbf X)=
\frac{\trans(E;\mathbf X)(-\partial_E f_0)}
{\Lfn{0}},
\label{eq:p}
\end{equation}
where $\Lfn{0}>0$, and $p(E;\mathbf X)dE$
represents the fraction of the electrical
conductance contributed by energies within
$[E,E+dE]$.
For any energy-dependent quantity $Q(E)$, we write
$\langle Q\rangle_p=\int dE\,Q(E)p(E;\mathbf X)$.
These averages describe transported energies
for a specified junction configuration $\mathbf X$,
rather than an ensemble of junction configurations.

The thermopower is set by the mean of this distribution,
\begin{equation}
S=-\frac{\langle E-\mu\rangle_p}{eT_0},
\label{eq:S_mean}
\end{equation}
and the electronic Lorenz number by its variance,
\begin{equation}
L_{\rm e}\equiv\frac{\kappa_e}{GT_0}
=\frac{\Var_p(E)}{e^2T_0^2},
\label{eq:lorenz_variance}
\end{equation}
where $\kappa_e$ is the electronic thermal conductance
at open circuit.
Conductance determines the total transmitted
spectral weight, thermopower its mean energy
relative to $\mu$, and the electronic Lorenz
number its energy variance in thermoelectric
units.\cite{mahan1996best,sato2026limitslorenznumberestimation}

Changes in junction parameters generally affect
both the total transmitted spectral weight
and its distribution in energy.
To distinguish these effects, we consider
variations of a junction parameter $X$ at fixed
reservoir chemical potential $\mu$, temperature
$T_0$, and all other junction parameters.
These variations are distinct from the electrical
and thermal biases defining the linear-response
coefficients.

We define the \emph{fractional spectral response}
\begin{equation}
\phi_X(E)
=
\frac{\partial\ln\trans(E;\mathbf X)}{\partial X},
\end{equation}
which describes the fractional change in
transmission at each energy per unit change
in $X$.
At isolated transmission zeros, $\phi_X$ may
diverge even when its transmission-weighted
moments remain finite.
For example, a displacement of a quadratic
transmission node produces a simple pole in
$\phi_X$, while both $\trans\phi_X$ and
$\trans\phi_X^2$ remain finite.
Throughout, the corresponding integrands are
understood through their limits at these energies.

The fractional spectral response determines
both the change in the total transmitted
spectral weight and its redistribution in
energy.
Differentiating $\Lfn{0}$
gives
\begin{equation}
\frac{\partial\ln G}{\partial X}
=\langle\phi_X\rangle_p,
\label{eq:g}
\end{equation}
while the normalized distribution changes by
$\partial_X\ln p=\phi_X-\langle\phi_X\rangle_p$.
This derivative is the \emph{statistical score} of the
transport-energy distribution and has zero mean.
Conductance therefore responds to the mean fractional
change in transmission, while deviations from this mean
redistribute spectral weight among the transmitted
energies.
Differentiating Eq.~\eqref{eq:S_mean} gives the
thermopower response
\begin{equation}
\frac{\partial S}{\partial X}
=
-\frac{1}{eT_0}
\Cov_p(E-\mu,\phi_X),
\label{eq:dS_general}
\end{equation}
where $\Cov_p(A,B)=\langle AB\rangle_p-
\langle A\rangle_p\langle B\rangle_p$.
Thermopower sensitivity is thus set by the covariance of
the fractional spectral response with energy.
Consider, for example, a redistribution of
transmitted spectral weight from energies
below the chemical potential to energies
above it.
Provided the total transmitted spectral
weight is conserved, such a redistribution
leaves the conductance unchanged but increases
the mean transmitted energy and consequently
decreases the thermopower.

The electronic Lorenz number responds in the same way
through the energy variance
(Appendix~\ref{sec:projections}).

The salient point is that the thermopower may be insensitive
to a junction parameter even when the transmission is strongly
energy dependent; the critical aspect is not the energy
dependence of the transmission itself, but the extent to which
its fractional change with the parameter is correlated with
the energy of the transmitted electrons.

When transmission and its fractional response vary
smoothly across the thermal window, the leading terms of
$S$ and $\partial_XS$ are the Mott
relation\cite{jonson1980mott,lunde2005mott} and its
parameter derivative (Appendix~\ref{app:lowT}).
Changes in molecule--electrode coupling then alter the
conductance strongly and the thermopower
little,\cite{Paulsson03b,bergfield2024identifying} because
the fractional change in transmission varies only weakly
with energy.
Near transmission nodes or narrow resonances this
expansion may fail, but Eq.~\eqref{eq:dS_general} remains
exact, provided that the transmission-weighted moments
are finite.

\subsection{Sensitivity bounds and spectral information}
\label{sec:information_bound}

We refer to the derivative of an observable with respect
to a junction parameter $X$ as its \emph{response} to $X$
and to the magnitude of this derivative as its
\emph{sensitivity}.
Applying the Cauchy--Schwarz inequality to
Eq.~\eqref{eq:dS_general} and using
Eq.~\eqref{eq:lorenz_variance} bounds the thermopower
sensitivity,\cite{rao1945,Dechant2020Fluctuation}
\begin{equation}
\left|\frac{\partial S}{\partial X}\right|
\leq B_X
\equiv\sqrt{L_{\rm e}\,\mathcal I_X[p]},
\label{eq:Bi}
\end{equation}
where
\begin{equation}
\mathcal I_X[p]
\equiv
\left\langle
\left(\frac{\partial\ln p}{\partial X}\right)^2
\right\rangle_p
=
\Var_p(\phi_X)
\label{eq:fisher_single}
\end{equation}
is the Fisher information of the transport-energy
distribution.

The sensitivity bound thus separates two
contributions with distinct physical origins.
The electronic Lorenz number characterizes
the energetic width of transport, while the
spectral Fisher information characterizes
how strongly the normalized transport-energy
distribution changes with $X$.
Related statistical bounds on observable
responses have been developed in more general
settings.\cite{Dechant2020Fluctuation,owen2020universal}
For coherent conductors, response bounds have been
obtained for current fluctuations under changes in the
reservoir temperatures and chemical potentials at fixed
scattering matrix,\cite{blasi2026thermoelectric} and
Fisher information has been used to assess how precisely
a conductor parameter can be estimated from the
transferred charge.\cite{khandelwal2025current}
Equation~\eqref{eq:Bi} instead limits the change in
thermopower when the junction itself is varied, through
the Fisher information of the transport-energy
distribution.

The bound need not be saturated.
Writing the correlation coefficient between
transmitted energy and the fractional spectral
response as
$\rho_X=\Cov_p(E,\phi_X)/
(\sigma_E\sigma_{\phi_X})$,
the exact thermopower response for $B_X>0$ is
\begin{equation}
\frac{\partial S}{\partial X}
=-\rho_X B_X,
\label{eq:dS_rhoB}
\end{equation}
where $|\rho_X|\leq1$.
Thermopower therefore resolves a fraction $\rho_X^2$ of the
spectral Fisher information.

For a given electronic Lorenz number,
Eq.~\eqref{eq:dS_rhoB} distinguishes two ways
in which thermopower can remain insensitive
to a junction parameter.
The normalized distribution may change very
little, giving small $\mathcal I_X[p]$, or
it may change in a way that is weakly correlated
with transmitted energy, giving small $|\rho_X|$.
In the latter case, substantial spectral
redistribution can occur without appreciably
shifting the mean transmitted energy.

Throughout this work, \emph{information} refers
to $\mathcal I_X[p]$, a property of the
transport-energy distribution at a specified
junction configuration.
It measures how distinguishable the normalized
distribution becomes when $X$ changes.
It is not the statistical information contained
in a set of measured conductances and
thermopowers, which depends also on the
measurement noise.
Because $p(E)$ is normalized, $\mathcal I_X[p]$
does not include changes in the total transmitted
weight.
These are carried entirely by the conductance.
Because the score has zero mean, averaging
$\phi_X^2$ gives
\begin{equation}
\left\langle\phi_X^2\right\rangle_p
=
\left(\frac{\partial\ln G}{\partial X}\right)^2
+\mathcal I_X[p],
\label{eq:amplitude_information}
\end{equation}
which separates the mean-square spectral response
into a part seen by conductance and a part
seen only by the shape of the distribution.
How much of the latter is reflected in a given
transport coefficient depends on the coefficient.

The information available about a junction parameter is
thus observable dependent.
A change in transmission may appear in the conductance,
in the thermopower, in both, or in neither.
Appendix~\ref{sec:projections} extends this analysis to
the electronic Lorenz number and derives a joint bound.

In the smooth-spectrum limit of
Eq.~\eqref{eq:generalized_mott}, the statistical
score becomes linear in energy when
$\phi_X'(\mu)\neq0$.
Consequently $|\rho_X|\rightarrow1$ as
$T_0\rightarrow0$, and the thermopower sensitivity
bound becomes asymptotically tight.

\subsection{Constraints on finite changes in thermopower}
\label{sec:inference}

The bound $B_X$ describes an infinitesimal change
in a junction parameter.
Molecular junctions, however, differ from one
realization to the next by finite and often
poorly known amounts.
How large a change in thermopower can be
attributed to a change in electrode coupling
alone?

Suppose a junction parameter $X$ is restricted
to the interval $[X^-,X^+]$.
At fixed values of all other junction parameters,
integrating the thermopower sensitivity bound
over this interval gives
\begin{equation}
\max_X S-\min_X S
\leq\mathcal B_X
\equiv
\int_{X^-}^{X^+}B_X(x)\,dx.
\label{eq:finite_coupling_bound}
\end{equation}
Since thermopower is proportional to the mean
transmitted energy, the integrated bound limits
how far the centroid of the transport-energy
distribution can shift as $X$ varies over its
allowed range.
No probability distribution of junction
parameters or monotonic dependence of
thermopower on $X$ is required.

Equation~\eqref{eq:finite_coupling_bound}
provides a direct model-exclusion criterion.
Choosing any reference value $\tilde X$
within the allowed interval, compatibility
with a measured thermopower $S_{\rm obs}$
necessarily requires
\begin{equation}
|S(\tilde X)-S_{\rm obs}|
\leq
\epsilon_S+\mathcal B_X,
\label{eq:bound_compatibility}
\end{equation}
where $\epsilon_S$ is the measurement tolerance.

For example, consider a molecular junction
with uncertain electrode coupling and level
alignment.
If Eq.~\eqref{eq:bound_compatibility} is
violated for every level alignment compatible
with the measured conductance,
no allowed variation in electrode coupling
can reconcile the model with both observables.

Satisfying this inequality, however, does not
establish model compatibility.
The integrated bound is conservative, and both
observables must still be reproduced by the
same junction configuration.

We next examine how variations in electrode
coupling and molecular level alignment
redistribute transmitted spectral weight
in junctions with and without destructive
quantum interference.

\begin{figure*}[!t]
    \centering
    \begin{minipage}[b]{0.69\textwidth}
        \centering
        \includegraphics[width=\linewidth]{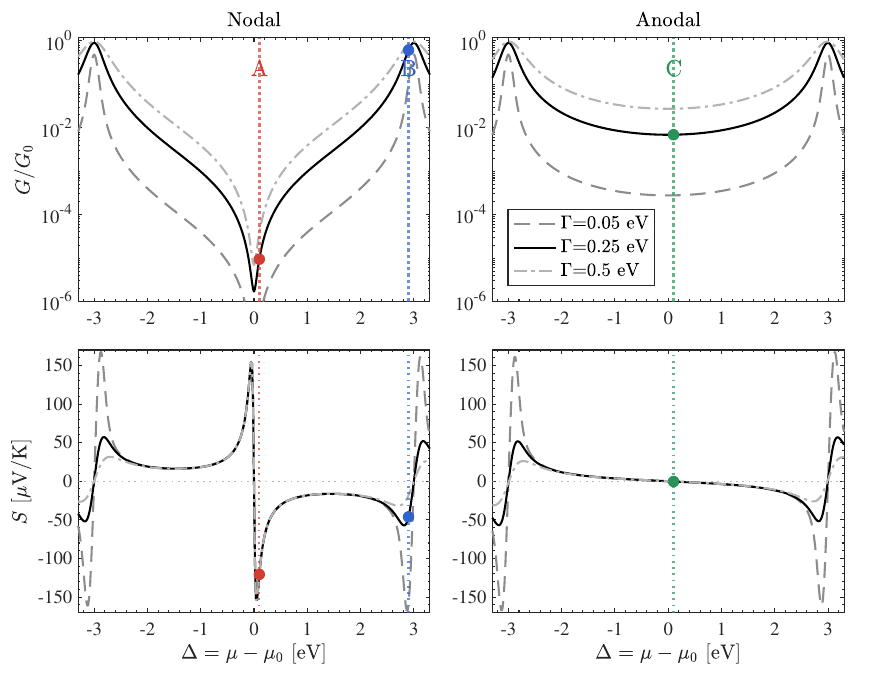}
        \par\vspace{3pt}
        \textbf{(a)} Conductance and thermopower
    \end{minipage}
    \begin{minipage}[b]{0.3\textwidth}
        \centering
        \includegraphics[width=\linewidth]{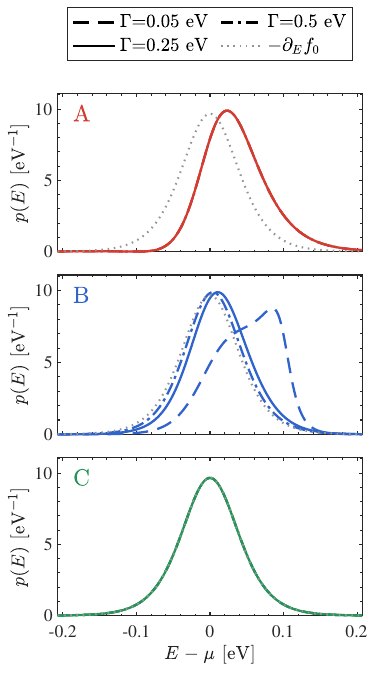}
        \par\vspace{3pt}
        \textbf{(b)} Transport-energy distributions
    \end{minipage}
\caption{
(a) Electrical conductance and thermopower versus
level alignment for nodal (left) and anodal (right)
junctions with frontier transitions separated by
$2t=6$ eV and midgap energy $\mu_0=0$.
The symmetric per-electrode coupling strengths are
$\Gamma=0.05$, $0.25$, and $0.5$ eV.
Colored markers identify three operating points:
A (nodal, $\Delta=0.1$ eV),
B (nodal, $\Delta=2.9$ eV),
and C (anodal, $\Delta=0.1$ eV).
(b) Corresponding normalized transport-energy
distributions $p(E)$ at the selected operating points,
compared with the equilibrium thermal kernel
$-\partial_E f_0$ (dotted line).
Near midgap (A,C), changes in coupling primarily
rescale transmission, while near resonance (B),
coupling-induced broadening appreciably reshapes
the transport-energy distribution.
All calculations use $T_0=300$ K.
}
    \label{fig:response_curves}
\end{figure*}

\begin{figure*}[t]
\centering
\includegraphics[width=\linewidth]{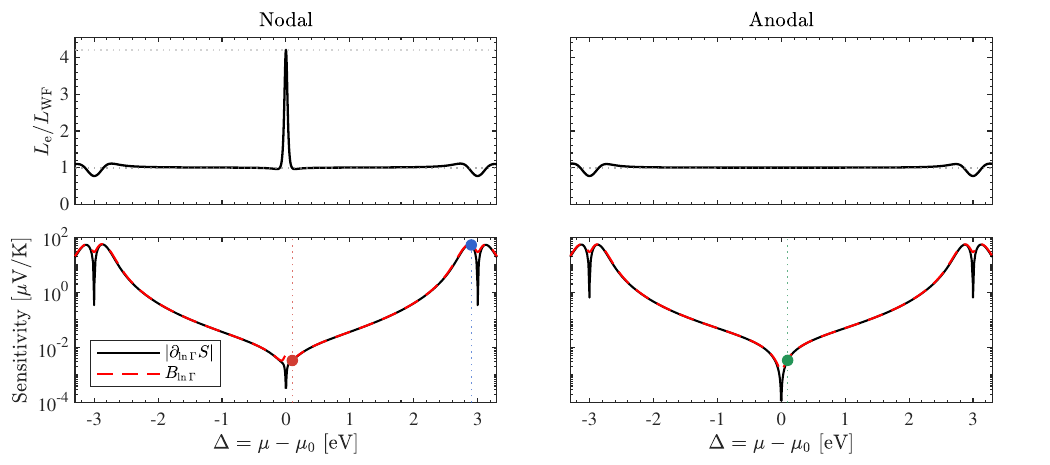}
\caption{
The electronic Lorenz ratio, thermopower sensitivity to
electrode coupling, and its statistical bound for
nodal (left) and anodal (right) junctions.
Upper panels: Near the quadratic interference node,
the electronic Lorenz ratio $L_{\rm e}=\kappa_e/(GT_0)$
is strongly enhanced, approaching
$L_{\rm e}/L_{\rm WF}=21/5$, where
$L_{\rm WF}=(\pi^2/3)(k_B/e)^2$ is the
Wiedemann--Franz value.
The anodal junction, by contrast, remains close to
the Wiedemann--Franz value near midgap.
Lower panels: Thermopower sensitivity to fractional
changes in electrode coupling,
$|\partial_{\ln\Gamma}S|$ (solid black),
and its statistical bound
$B_{\ln\Gamma}$ (dashed red).
Despite large differences in their Lorenz ratios
near the midgap nodal energy, both junctions exhibit weak thermoelectric
sensitivity to the coupling $\Gamma$, demonstrating that an
enhanced energy variance need not imply enhanced
coupling sensitivity.
The proximity of the bound to the actual sensitivity
reflects the degree of correlation between transmitted
energy and the fractional spectral response.
Colored markers identify the operating points
A--C from Fig.~\ref{fig:response_curves}.
All calculations use $t=3$ eV,
$\Gamma=0.25$ eV, and $T_0=300$ K.
}
\label{fig:sensitivity_bounds}
\end{figure*}

\section{Coupling and Alignment in Nodal and Anodal Junctions}
\label{sec:results}

The transmission of a molecular junction can be obtained
from many-body theory.
Within molecular Dyson equation (MDE) theory,
the junction Green function is related to that
of the isolated interacting molecule through
the exact identity\cite{bergfield2009many}
\begin{equation}
\myG=
\left[
\myG_{\rm mol}^{-1}
-\Sigma_L^r-\Sigma_R^r
-\Delta\Sigma_{\rm C}^r
\right]^{-1},
\label{eq:frontier_embedded}
\end{equation}
where $\Sigma_{L,R}^r$ describe electrode coupling
and $\Delta\Sigma_{\rm C}^r$ accounts for the
resulting change in the molecular Coulomb
self-energy.
We neglect the latter correction, as appropriate
in the elastic cotunneling
regime,\cite{bergfield2009many} while retaining
intramolecular correlations through
$\myG_{\rm mol}$.
The transmission is\cite{meir1992landauer}
\begin{equation}
\trans(E)=
\Tr\!\left[
\bm{\Gamma}_L\myG
\bm{\Gamma}_R\myG^\dagger
\right],
\label{eq:frontier_transmission}
\end{equation}
where we adopt the wide-band approximation,
$\Sigma_\alpha^r=-i\bm{\Gamma}_\alpha/2$,
with constant Hermitian shifts absorbed into
the molecular parameters.

Away from resonance, transport is often dominated by the
frontier electron-removal and electron-addition transitions.
Projecting the molecular Green function onto
these transitions gives
\begin{equation}
\myG_{\rm mol}(E)\simeq
\frac{C_-}{E-\varepsilon_-+i0^+}
+
\frac{C_+}{E-\varepsilon_++i0^+},
\label{eq:frontier_projection}
\end{equation}
where $\varepsilon_\pm$ and $C_\pm$ are the
transition energies and corresponding many-body
spectral-weight
matrices.\cite{bergfield2011number,bergfield2011novel}
Comparing junctions with and without destructive
interference allows us to examine how molecular
level alignment and electrode coupling influence
the sensitivity of thermopower.

We place the electron-removal and electron-addition
transitions at $\varepsilon_\pm=\mu_0\pm t$ and define the
level alignment $\Delta=\mu-\mu_0$.
We assume equal spectral weights and frontier
transition amplitudes of opposite parity with
respect to two effective contact orbitals,
labeled 1 and 2.
A common spectral-weight factor is absorbed
into the effective electrode coupling $\Gamma$.
The junction then reduces to an effective two-level model.

When both electrodes couple to the same orbital,
the frontier contributions cancel at midgap,
producing a transmission
node.\cite{solomon2008understanding,markussen2010relation,samang2017characterizing}
Coupling to different orbitals reverses their
relative sign and removes this cancellation.
Taking $\bm{\Gamma}_L=\Gamma|1\rangle\langle1|$
and $\bm{\Gamma}_R=\Gamma|j\rangle\langle j|$,
with $j=1$ (nodal) and $j=2$ (anodal), Eqs.~\eqref{eq:frontier_embedded}--\eqref{eq:frontier_projection}
then give
\begin{align}
\trans_{\rm n}(E)
&=
\frac{\Gamma^2x^2}
{(x^2-t^2)^2+\Gamma^2x^2},
\label{eq:Tsame}\\
\trans_{\rm an}(E)
&=
\frac{\Gamma^2t^2}
{(x^2-t^2-\Gamma^2/4)^2+\Gamma^2x^2},
\label{eq:Topp}
\end{align}
where $x=E-\mu_0$.
Both junctions therefore share the same isolated
transition energies and electrode coupling
strengths but differ in their interference
structure.
All transport coefficients are evaluated using
the full finite-temperature integrals.

We vary both electrode couplings together at fixed contact
geometry and level alignment.
The fractional spectral response of the nodal junction is
then $\phi_{\ln\Gamma}=2(1-\trans_{\rm n})$, and
$\phi_{\ln\Gamma}\leq2$ in both junctions
(Appendix~\ref{app:model}).
Off resonance and for $\Gamma\ll t$, a fractional increase in
coupling thus raises the transmission by about twice that fraction.
Near a resonance the response is much smaller, so that
coupling broadens the spectral features.

When the transport window lies sufficiently
far from the frontier resonances, the broadening
corrections become small and both transmissions
approach the multiplicative form
$\trans(E;\Gamma)\simeq\Gamma^2F(E)$.
Equations~\eqref{eq:g} and~\eqref{eq:dS_general}
then give
\begin{equation}
\frac{\partial\ln G}{\partial\ln\Gamma}
\simeq 2,\qquad
\frac{\partial S}{\partial\ln\Gamma}
\simeq 0.
\label{eq:amplitude_responses}
\end{equation}
This behavior does not require
a slowly varying transmission.
Even a pronounced interference feature can
exhibit coupling robustness provided its
energy dependence remains largely unchanged
as coupling varies.

Figure~\ref{fig:response_curves} illustrates
the effects of electrode coupling on the
conductance and thermopower of the nodal and
anodal junctions.
We take $t=3$ eV and $T_0=300$ K, and consider
three representative operating points at the
reference coupling $\Gamma_0=0.25$ eV.
Points A (nodal) and C (anodal) lie near
midgap at $\Delta=0.1$ eV, while B (nodal) lies near the
addition resonance at $\Delta=t-0.1$ eV.

At A and C, changing coupling substantially
affects conductance while leaving thermopower
nearly unchanged.
The thermopowers themselves, however, are
markedly different.
At A, the nearby interference node suppresses
transmission below the chemical potential,
producing a strongly asymmetric transport-energy
distribution and a thermopower of
$-120.64\,\mu{\rm V/K}$.
The nearly symmetric anodal distribution at C
gives a thermopower of only
$-0.325\,\mu{\rm V/K}$.

Despite this difference of more
than two orders of magnitude in thermopower,
the sensitivities to electrode coupling at
A and C differ by less than $2\%$.
The corresponding values of
$\partial_{\ln\Gamma}S$ are
$3.37$ and $3.41\,{\rm nV/K}$, respectively.
Near the frontier resonance, electrode-induced
broadening appreciably redistributes spectral
weight within the thermal window, increasing
the thermopower sensitivity to
$52.35\,\mu{\rm V/K}$ at B.

The origin of this behavior can be understood
from the two factors entering the sensitivity
bound [Eq.~\eqref{eq:Bi}].
The upper panels of Fig.~\ref{fig:sensitivity_bounds}
show the electronic Lorenz number normalized
by the Wiedemann--Franz value
$L_{\rm WF}=(\pi^2/3)(k_B/e)^2$, which measures the
variance of transmitted energies relative to that of the
equilibrium thermal window.

At the interference node, the quadratic
energy dependence of transmission suppresses
transport near the center of the thermal
window and preferentially weights its tails.
The resulting energy variance is enhanced by
a factor of $21/5$ in the quadratic-node
limit.\cite{bergfield2009thermoelectric,karki2020wiedemann}
The anodal junction, by contrast, approaches
the Wiedemann--Franz value near midgap.
At A, where the nodal thermopower is large,
the Lorenz number has already returned to
$L_{\rm e}/L_{\rm WF}=0.989$.
The enhancement falls quickly with alignment,
to $2.81$ at $\Delta=25$ meV and $1.51$ at
$50$ meV.
The enhanced energy variance and large
thermopower therefore occur at distinct
level alignments.

The lower panels of Fig.~\ref{fig:sensitivity_bounds}
compare the thermopower sensitivity to electrode
coupling with its statistical bound.
For the nodal junction, the spectral Fisher information and
the bound are (Appendix~\ref{app:model})
\begin{align}
\mathcal I_{\ln\Gamma}[p]
&=4\Var_p(\trans_{\rm n}),
\nonumber\\
B_{\ln\Gamma}
&=2\sqrt{L_{\rm e}}\,\sigma_{\trans_{\rm n}},
\label{eq:nodal_bound}
\end{align}
where
$\sigma_{\trans_{\rm n}}^2=\Var_p(\trans_{\rm n})$
and $B_{\ln\Gamma}=\Gamma B_\Gamma$.
A generalization of these relations to common
rank-one contacts is given in
Appendix~\ref{app:rankone}.

Near the interference node, transmission varies
strongly in relative terms but remains small
throughout the thermal window.
Its small absolute variance therefore suppresses
the spectral Fisher information despite the
enhanced variance of transmitted energies.
Thus, neither a large thermopower nor a
substantial violation of the Wiedemann--Franz
law necessarily implies strong sensitivity
to electrode coupling.

The proximity of the calculated thermopower
sensitivities to their bounds provides further
insight into the origin of coupling robustness.
At A and B, the mean transmitted energy resolves
$90.4\%$ and $92.5\%$, respectively, of the
spectral Fisher information associated with
electrode coupling.
Nevertheless, the thermopower sensitivities
at these two operating points differ by more
than four orders of magnitude.
The weak coupling response at A therefore
arises primarily from the small magnitude
of the spectral redistribution.
Thermopower remains sensitive to most of the
redistribution that does occur.

A change in level alignment, which can be produced
electrostatically,\cite{kim2014electrostatic,li2019gate}
instead displaces the spectrum in energy.
At fixed coupling, both transmission functions depend on
energy only through $x=E-\mu+\Delta$, so that
$\phi_\Delta=\partial_E\ln\trans$.
At midgap, both transmissions are even about $\mu$, so that
the coupling response is even in energy while the alignment
response is odd.
To first order, coupling therefore changes the conductance
but not the thermopower, while a level shift changes the
thermopower but not the conductance.
This division follows from symmetry and holds for both
junctions, whereas the magnitude of the response is
determined by interference.
A level shift of $1$ meV from midgap changes the thermopower
by $6.7\,\mu{\rm V/K}$ in the nodal junction, but by only
$0.003\,\mu{\rm V/K}$ in the anodal junction.
Even in the nodal junction, thermopower resolves only $5/21$
of the associated spectral Fisher information in the
quadratic-node limit (Appendix~\ref{app:node}).

Away from midgap, a level shift generally changes both
observables.
The insensitivity of thermopower to coupling, by contrast,
does not rely on symmetry and persists until the frontier
resonances are approached.
An uncertain electrode coupling thus leaves the
conductance of a candidate junction largely unconstrained,
while its thermopower remains nearly fixed at each level
alignment.

\begin{figure*}[!t]
\centering
\begin{minipage}[b]{0.36\textwidth}
\centering
\includegraphics[width=\linewidth]{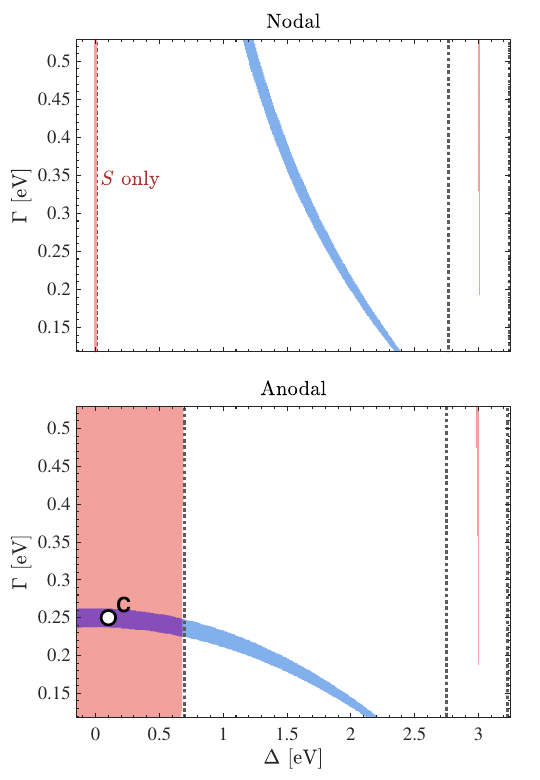}
\par\vspace{3pt}
\textbf{(a)} Measurement C
\end{minipage}\hspace{0.06\textwidth}
\begin{minipage}[b]{0.36\textwidth}
\centering
\includegraphics[width=\linewidth]{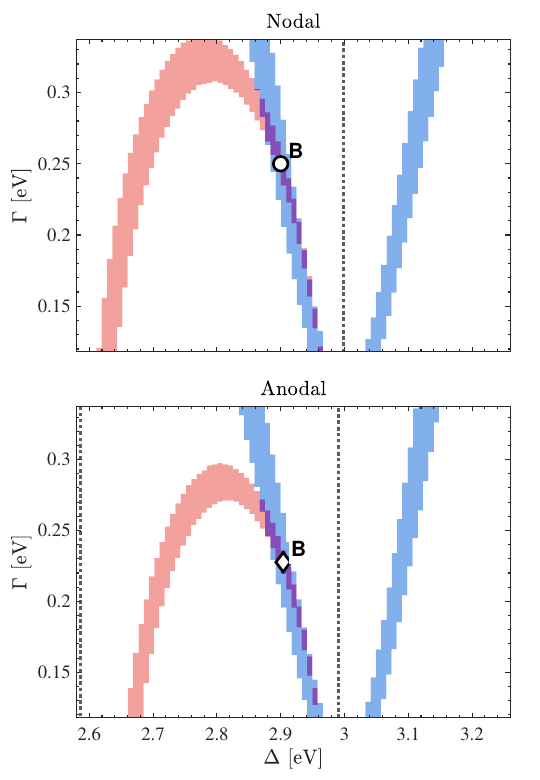}
\par\vspace{3pt}
\textbf{(b)} Measurement B
\end{minipage}
\caption{
Level alignments and electrode couplings consistent
with measurements (a) C and (b) B of
Fig.~\ref{fig:response_curves} for the nodal
(upper panels) and anodal (lower panels) junction
models.
Blue and red regions indicate configurations
consistent with the measured conductance and
thermopower, respectively, whereas purple regions
indicate agreement with both.
Circles denote the configurations used to generate
the measurements.
(a) The regions of agreement with the measured
conductance and thermopower overlap only for the
anodal model.
For the nodal model, the thin dashed lines near
$\Delta=0$ and dotted lines elsewhere delimit the
level alignments allowed by
Eq.~\eqref{eq:bound_compatibility}.
(b) Both junction models are consistent with
measurement B, with the corresponding configuration
of the anodal model indicated by the diamond.
The measurement tolerances are $0.1G_{\rm obs}$
and $2\,\mu{\rm V/K}$, with $t=3$ eV,
$\Gamma_0=0.25$ eV, and $T_0=300$ K.
Only part of the allowed parameter range is shown.
}
\label{fig:measurement_B}
\end{figure*}

\begin{figure}[!t]
\centering
\includegraphics[width=\columnwidth]{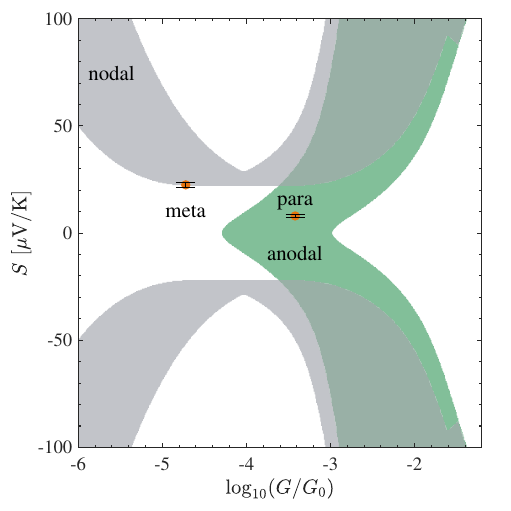}
\caption{
Conductance and thermopower accessible to nodal (gray) and
anodal (green) junction models,
compared with measurements of para- and meta-linked OPE3
monolayers (symbols; conductance per molecule, with error
bars on $S$).\cite{miao2018influence}
The model regions are calculated for $2t=4.4$ eV, equal
spectral weights, $|\Delta|\leq1.1t$, and couplings within a
factor of $e^{0.75}$ of $\Gamma=0.034$ eV at $T_0=300$ K.
The para measurement lies outside the nodal region and the
meta measurement outside the anodal region.
}
\label{fig:joint_distribution}
\end{figure}

\section{Excluding Junction Models with Conductance and Thermopower}
\label{sec:discrimination}
\label{sec:model_inference}

\subsection{Model junctions}

We first apply the criterion of
Eq.~\eqref{eq:bound_compatibility} to the nodal and anodal junction models of
Figs.~\ref{fig:response_curves} and~\ref{fig:sensitivity_bounds},
treating the operating points C and B as measurements.
The level alignment and coupling are allowed to vary over
$|\Delta|\leq 1.1t$ and
$\Gamma_0 e^{-0.75}\leq\Gamma\leq\Gamma_0 e^{0.75}$,
where $t=3$ eV and $\Gamma_0=0.25$ eV.

Measurement C is generated by a configuration of the anodal
model, with
$G_{\rm obs}/G_0=0.006939$ and
$S_{\rm obs}=-0.325\,\mu{\rm V/K}$.
The nodal model can reproduce either value separately
[Fig.~\ref{fig:measurement_B}(a)].
Reproducing the conductance requires
$|\Delta|\gtrsim 1.15$ eV.
At $\Delta=1.15$ eV, varying the coupling over
the allowed range changes the conductance by a factor of 20,
while the thermopower varies only from $-17.16$ to
$-17.06\,\mu{\rm V/K}$.
The calculated variation of $0.104\,\mu{\rm V/K}$ nearly
saturates the integrated bound of $0.105\,\mu{\rm V/K}$.
Taking $\Gamma_0$ as the reference coupling in
Eq.~\eqref{eq:bound_compatibility}, for every level alignment
consistent with the measured
conductance the discrepancy in thermopower exceeds the
sum of the integrated bound and the measurement tolerance
by at least $13.76\,\mu{\rm V/K}$.
The nodal model is thus excluded.

Measurement B is generated by a configuration of the nodal
model, with
$G_{\rm obs}/G_0=0.6144$ and
$S_{\rm obs}=-46.14\,\mu{\rm V/K}$.
In this case a configuration of the anodal model, with
$\Delta\simeq 2.9024$ eV and
$\Gamma\simeq 0.2296$ eV, reproduces both
measurements to numerical precision
[Fig.~\ref{fig:measurement_B}(b)].

At C, the level alignments required to reproduce $G$ and
$S$ in the nodal model are incompatible.
Matching the conductance places the chemical potential
too far from the node to account for the small measured
thermopower, even allowing for the uncertainty in coupling.
At B, different choices of level alignment and coupling
give the same thermally averaged transmission and the same
mean transmitted energy in the two models.
Even arbitrarily precise measurements of $G$ and $S$ at B
would leave the interference structure undetermined.

The weak dependence of $S$ on electrode coupling is thus
an advantage in distinguishing the two models at C.
More generally, an observable that provides little
information about one junction parameter may be
particularly useful in determining another.
For a given model of an off-resonant junction, one can
often infer the level alignment from the thermopower
with little knowledge of the coupling and then use
the conductance to determine the coupling.

\subsection{Para- and meta-linked OPE3}

Miao \emph{et al.}\cite{miao2018influence} measured the
conductance and thermopower of gold junctions bridged by
para- and meta-linked oligo(phenylene ethynylene)
dithiols (OPE3).
Their calculations yield a transmission node between
the frontier resonances of the meta junction that is
absent in the para junction.
To what extent can the presence or absence of a node
be inferred from the measured conductance and thermopower?

For monolayers of para- and meta-linked OPE3, the measured
thermopowers are $8.0\pm0.8$ and $22.5\pm1.1\,\mu{\rm V/K}$,
respectively, with corresponding conductances of
$3.8\times10^{-2}G_0$ and $1.9\times10^{-3}G_0$.\cite{miao2018influence}
We use the monolayer data owing to the smaller uncertainties
in $S$ and divide the conductances by the estimated number
of molecules, $N=100$ (Appendix~\ref{app:ope3}).

Figure~\ref{fig:joint_distribution} compares these data
with the values of $G$ and $S$ accessible to the nodal and
anodal models for equal spectral weights and level
alignments $|\Delta|\leq1.1t$.
We choose $2t=4.4$ eV so that introducing a
node into the anodal fit to the para junction reproduces
the meta thermopower within experimental uncertainty.
The para fit gives $\Delta\simeq-1.02$ eV and
$\Gamma\simeq0.034$ eV.
For both models we allow the coupling to vary by a
factor of $e^{0.75}\simeq 2.1$ in either direction about
this value.

As at C, the nodal model can reproduce the conductance
of the para junction over a range of level alignments.
At each of these alignments the discrepancy in thermopower
exceeds the integrated bound and the experimental uncertainty
together by at least $13.5\,\mu{\rm V/K}$.
The para data thus exclude the nodal model throughout the
allowed coupling range.
The restriction to $|\Delta|\leq1.1t$ is essential; a chemical
potential far outside the gap between the frontier resonances,
which is not expected for these junctions, could reproduce both
observables.
The exclusion holds provided that the two frontier
transitions have comparable spectral weights, with ratios up
to about 3:1 (Appendix~\ref{app:ope3}).

For the meta junction, consider first varying only the
electrode coupling in the anodal fit to the para junction.
Over the allowed range of couplings the conductance
varies by a factor of 20, while the thermopower varies
by only $0.0106\,\mu{\rm V/K}$, compared with
an integrated bound of $0.0107\,\mu{\rm V/K}$.
A change in coupling alone thus cannot account for the
measured difference of $14.5\,\mu{\rm V/K}$.
Allowing the levels to shift as well, we find by direct
calculation that fitting both monolayers with the anodal
model requires couplings differing by a factor of at
least six (Appendix~\ref{app:ope3}).
For comparable couplings the meta data thus exclude the
anodal model and are consistent with the nodal model.

The difference between the two thermopowers is consistent
with a node about 1.0 eV above the Fermi energy
(Appendix~\ref{app:ope3}), compared with 1.3 eV obtained by
Miao \emph{et al.}\cite{miao2018influence} from a
first-principles calculation of the transmission spectrum.

For the para junction, the critical aspect is that, at each
level alignment compatible with its measured conductance, the change
in thermopower required to bring the nodal model into agreement
with experiment exceeds that allowed by the integrated
sensitivity bound, even when the experimental uncertainty is
included; the exclusion therefore requires no knowledge of the
coupling beyond its allowed range.
For the meta junction, the insensitivity of the thermopower to
electrode coupling requires instead a substantial change in
level alignment within the anodal model, which in turn gives
rise to a conductance considerably larger than that observed
for comparable couplings.
Although we have considered the electrode coupling here, the
same test applies to any junction parameter whose integrated
bound remains small over its physically accessible range.

\section{Conclusions}
\label{sec:conclusion}

We have expressed the sensitivity of molecular
thermoelectric transport in terms of the normalized
distribution of transmitted energies.
Conductance responds to the mean fractional change
in transmission, while thermopower responds to its
covariance with transmitted energy.
Together with the electronic Lorenz number, the spectral
Fisher information of this distribution bounds the
thermopower response.
The thermopower thus has access to at most this information,
and for a quadratic node at the chemical potential it recovers
$5/21$ of the information about the position of the node.
Neither observable is intrinsically more informative, since
which one responds depends on the parameter that is varied
and on the position of the chemical potential relative to
features in the transmission.

Away from the frontier resonances, electrode coupling
primarily rescales transmission, strongly changing the
conductance while leaving the thermopower nearly unchanged,
even near an interference node where the Wiedemann--Franz law
is substantially violated.
Integrating the sensitivity bound over the allowed couplings
limits the thermopower change that coupling can produce, and
thereby provides a criterion for excluding candidate junction
models.
For reported OPE3 monolayers, the para measurement excludes
the nodal model with comparable spectral weights and a chemical
potential within the gap between the frontier resonances, whatever
the coupling within the allowed range.
The meta measurement excludes the anodal model, provided
that the two junctions have similar couplings.

Common scaling of the electrode couplings, independent
changes in contact matrix elements, and shifts of
molecular levels produce different responses, and additional
channels and dephasing can lift interference
zeros.\cite{bergfield2025quantuminterferencesupernodesthermoelectric}
Extending the analysis to the electronic thermal conductance
requires separating the electronic contribution to heat
conduction,\cite{cui2019thermal,mosso2019thermal,gemma2023full}
which calculations find to be dominated by phonons in
similar junctions.\cite{klockner2017tuning}
The comparison with measured junctions has likewise been
limited to models with equal contacts and without background
channels.

\begin{acknowledgments}
This work was supported by the National Science Foundation under
Award No.~PHY-2412920.
\end{acknowledgments}

\clearpage
\appendix
\section{Sensitivity relations}
\label{app:sensitivity}

\subsection{Energy variance and joint sensitivity bounds}
\label{sec:projections}

The main text considers the thermopower.
The same argument applies to any quantity $Q(E)$ without
explicit dependence on $X$.
With the score
\begin{equation}
\frac{\partial\ln p(E)}{\partial X}
=\phi_X(E)-\langle\phi_X\rangle_p,
\label{eq:score}
\end{equation}
differentiating its average gives
\begin{equation}
\frac{\partial\langle Q\rangle_p}{\partial X}
=
\left\langle Q\frac{\partial\ln p}{\partial X}
\right\rangle_p
=
\Cov_p(Q,\phi_X).
\label{eq:moment_response_general}
\end{equation}
The Cauchy--Schwarz inequality then
gives\cite{rao1945,Dechant2020Fluctuation}
\begin{equation}
\left|
\frac{\partial\langle Q\rangle_p}{\partial X}
\right|
\leq
\sqrt{\Var_p(Q)\mathcal I_X[p]}.
\label{eq:general_bound}
\end{equation}
Equations~\eqref{eq:dS_general} and~\eqref{eq:Bi} are the
case $Q=E-\mu$.

The appearance of the energy variance in
thermal transport has a simple physical
interpretation.
Under open-circuit conditions, the thermovoltage
established across the junction cancels the
net particle current.
The resulting particle current per unit energy
is proportional to
$(E-\langle E\rangle_p)p(E)$, so that particles
above and below the mean transmitted energy
flow in opposite directions.
Although these particle currents cancel,
they carry different amounts of energy,
giving rise to a net heat current.

Even a redistribution that leaves both
conductance and thermopower unchanged can
affect thermal transport.
Differentiating Eq.~\eqref{eq:lorenz_variance}
gives
\begin{equation}
\frac{\partial\ln L_{\rm e}}{\partial X}
=
\frac{
\Cov_p\!\left(
[E-\langle E\rangle_p]^2,\phi_X
\right)
}{\Var_p(E)},
\label{eq:lorenz_response}
\end{equation}
and $\partial_X\ln\kappa_e=\partial_X\ln G
+\partial_X\ln L_{\rm e}$.
A redistribution of spectral weight toward
the tails of the transport-energy distribution
can increase its variance without shifting
its mean.
Thus, two junction configurations exhibiting
identical conductance and thermopower can
carry different electronic heat currents
under the same applied temperature difference.

A redistribution of spectral weight that
leaves thermopower unchanged can nevertheless
affect the electronic thermal conductance.
How much of this redistribution is reflected
in the energy variance, and how much remains
undetected by all three transport coefficients?

To address these questions, we consider the
response of an arbitrary transport moment.
Differentiating Eq.~\eqref{eq:onsager} gives
\begin{equation}
\frac{1}{\Lfn{0}}
\frac{\partial\Lfn{n}}{\partial X}
=
\left\langle(E-\mu)^n\phi_X\right\rangle_p.
\label{eq:moment_projection}
\end{equation}
Each moment response is thus an inner product
of the fractional spectral response with a
power of energy, weighted by the transport-energy
distribution.
Consequently, any component of $\phi_X$ orthogonal
to $1$, $E-\mu$, and $(E-\mu)^2$ under this
weighting leaves $G$, $S$, and $\kappa_e$
unchanged to first order.

Since successive powers of energy are generally
not orthogonal, we introduce polynomials $P_j(E)$
of degree $j$ satisfying
$\langle P_iP_j\rangle_p=\delta_{ij}$
(Appendix~\ref{app:projections}).
The projections of the fractional spectral
response onto these polynomials are
$a_j=\langle P_j\phi_X\rangle_p$.
Such orthogonal expansions have been used
to determine the Fisher information resolved
by successive moments of a probability
distribution.\cite{kagan1976,jarrett1984,carron2011}

Using Eqs.~\eqref{eq:g}, \eqref{eq:dS_general},
and \eqref{eq:lorenz_response}, we obtain
\begin{align}
\frac{\partial\ln G}{\partial X}
&=a_0,
\label{eq:G_projection}\\
-\frac{1}{\sqrt{L_{\rm e}}}
\frac{\partial S}{\partial X}
&=a_1,
\label{eq:S_projection}\\
\frac{\partial\ln L_{\rm e}}{\partial X}
&=\gamma a_1+\sqrt{K-1-\gamma^2}\,a_2,
\label{eq:dL}
\end{align}
where $\gamma$ and $K$ are the skewness
and kurtosis of the transport-energy
distribution, respectively.

Conductance, thermopower, and the electronic
Lorenz number therefore probe the constant,
linear, and quadratic parts of the fractional
spectral response.
The skewness enters Eq.~\eqref{eq:dL} because,
for a distribution with nonzero skewness, a linear response
changes both the mean and the variance of the
transmitted energies.

The orthogonality of these projections provides
a corresponding decomposition of the spectral
Fisher information.
Normalization removes the constant contribution
$a_0$ from the fractional spectral response
[Eq.~\eqref{eq:score}], giving
\begin{equation}
\mathcal I_X[p]
=
a_1^2+a_2^2+
\left\langle(\phi_X^\perp)^2\right\rangle_p,
\label{eq:partition}
\end{equation}
where $\phi_X^\perp$ is the component orthogonal
to the first three polynomials.
The final term thus quantifies the spectral
redistribution that leaves all three transport
coefficients unchanged to first order.

Since this term is non-negative,
Eq.~\eqref{eq:partition} yields the joint
sensitivity bound
\begin{equation}
\frac{(\partial_X S)^2}{L_{\rm e}}
+
\frac{
\left(
\partial_X\ln L_{\rm e}
+\gamma\,\partial_X S/\sqrt{L_{\rm e}}
\right)^2
}{K-1-\gamma^2}
\leq\mathcal I_X[p].
\label{eq:joint}
\end{equation}
This is the transport form of the joint
mean--variance Fisher information bound
of Stein and Nossek.\cite{stein2017}
Equality holds when the fractional spectral
response is at most quadratic in energy
over the support of $p(E)$.

Equation~\eqref{eq:joint} establishes the
minimum spectral Fisher information required
to produce a given combination of thermopower
and Lorenz-number responses.
For example, when the thermopower sensitivity
saturates its bound, $a_2=0$, and the response
of the Lorenz number is determined entirely
by the thermopower response and the skewness.
For a symmetric transport-energy distribution,
the Lorenz number must then remain unchanged
to first order.
Electrical and electronic thermal conductance
therefore have identical fractional responses
under these conditions, even when the
Wiedemann--Franz law is strongly violated.

More generally, for $\mathcal I_X[p]>0$,
we define the fraction of the spectral Fisher
information resolved by transport moments
through order $N$ as
\begin{equation}
R_X^{(N)}
=
\frac{\displaystyle\sum_{j=1}^{N}a_j^2}
{\mathcal I_X[p]}.
\label{eq:R}
\end{equation}
In particular,
\begin{equation}
R_X^{(1)}=\rho_X^2,\qquad
R_X^{(2)}=\rho_X^2+
\frac{a_2^2}{\mathcal I_X[p]}.
\label{eq:R12}
\end{equation}
Thus, $R_X^{(1)}$ and $R_X^{(2)}$ quantify
how closely the thermopower and joint sensitivity
bounds are approached, respectively.
Their difference gives the additional fraction
of the spectral Fisher information resolved
by the energy variance.

\subsubsection{Orthogonal projections of the fractional spectral response}
\label{app:projections}

At a given junction configuration, we apply
the Gram--Schmidt procedure to successive
powers of $E-\mu$, using the transport-energy
distribution as the weight.
The resulting polynomials $P_j(E)$ of degree
$j$ satisfy
$\langle P_iP_j\rangle_p=\delta_{ij}$.

The first three orthonormal polynomials are
\begin{align}
P_0(E)&=1,\nonumber\\
P_1(E)&=\frac{E-\langle E\rangle_p}{\sigma_E},
\nonumber\\
P_2(E)&=
\frac{P_1^2-1-\gamma P_1}
{\sqrt{K-1-\gamma^2}},
\label{eq:polys}
\end{align}
where $\gamma=\langle P_1^3\rangle_p$ and
$K=\langle P_1^4\rangle_p$ are the skewness
and kurtosis of the transport-energy
distribution, respectively.
We assume that the required moments exist
and the polynomial norms are nonzero.

The conductance and thermopower projections
follow directly from Eqs.~\eqref{eq:g} and
\eqref{eq:dS_general}.
For the electronic Lorenz number,
Eq.~\eqref{eq:lorenz_response} gives
\begin{equation}
\frac{\partial\ln L_{\rm e}}{\partial X}
=
\left\langle(P_1^2-1)\phi_X\right\rangle_p.
\label{eq:lorenz_P1}
\end{equation}
Resolving $P_1^2-1$ into its linear and
quadratic projections using Eq.~\eqref{eq:polys}
yields Eq.~\eqref{eq:dL}.

A separate application of the Cauchy--Schwarz
inequality to Eq.~\eqref{eq:lorenz_P1} gives
\begin{equation}
\left|
\frac{\partial\ln\kappa_e}{\partial X}
-\frac{\partial\ln G}{\partial X}
\right|
\leq
\sqrt{(K-1)\mathcal I_X[p]},
\label{eq:kbound}
\end{equation}
where we have used
$\langle(P_1^2-1)^2\rangle_p=K-1$
and $L_{\rm e}=\kappa_e/(GT_0)$.

\subsection{Response near a quadratic transmission node}
\label{app:node}
\subsubsection{Residual response to electrode coupling}

At symmetric midgap alignment, a different
mechanism suppresses the thermopower response.
Both the nodal transmission and its coupling
response are even about $\mu$, so that parity
requires $S=\partial_{\ln\Gamma}S=0$.
Electrode coupling can nevertheless change
the relative contributions of different
energies to thermal transport.

To examine this residual spectral redistribution,
we expand Eq.~\eqref{eq:nodal_score} near the
interference node.
To leading order,
\begin{equation}
\frac{\partial\ln p}{\partial\ln\Gamma}
\simeq
-\frac{2\Gamma^2}{t^4}
\left(x^2-\langle x^2\rangle_p\right).
\label{eq:nodal_score_expansion}
\end{equation}
Increasing electrode coupling therefore reduces
the relative spectral weight at energies farther
from the node.
At $\Delta=0$, this redistribution narrows the
transport-energy distribution without shifting
its mean.
Consequently, both electrical and electronic
thermal conductance increase with coupling,
but the fractional increase in thermal
conductance is slightly smaller.

Since $x=E-\mu$ at symmetric alignment,
Eq.~\eqref{eq:nodal_score_expansion} is
proportional to the quadratic polynomial $P_2$.
The leading spectral redistribution is therefore
entirely reflected in the energy variance,
giving $R_{\ln\Gamma}^{(1)}=0$ and
$R_{\ln\Gamma}^{(2)}\rightarrow1$ in the
low-temperature limit.
Indeed, at $T_0=300$ K, the variance accounts
for $99.994\%$ of the spectral Fisher information.

Away from symmetric alignment, the same
quadratic response contains both linear and
quadratic projections about the mean transmitted
energy.
At A, including the variance response increases
the resolved fraction from $90.4\%$ to
$99.996\%$.
Thus, near the interference node, the mean
and variance together account for nearly all
of the spectral redistribution induced by
electrode coupling.

\subsubsection{Response to level alignment}

A level shift displaces the node through the thermal window.
Near the node, Eq.~\eqref{eq:Tsame} reduces to
\begin{equation}
\trans_{\rm n}(E)\simeq A(y+\Delta)^2,
\qquad A=\frac{\Gamma^2}{t^4},
\label{eq:quadratic_node}
\end{equation}
where $y=E-\mu$.
Evaluating the transport moments gives
\cite{nakanishi2007thermopower,bergfield2009thermoelectric}
\begin{equation}
\frac{G}{G_0}=A(\Delta^2+w^2),
\qquad
S=-\frac{2w^2\Delta}{eT_0(\Delta^2+w^2)},
\label{eq:node_GS}
\end{equation}
where $w=\pi k_BT_0/\sqrt3$ is the standard
deviation of the equilibrium thermal window
$-\partial_E f_0$, equal to $46.9$ meV at
$300$ K.
With the node at the chemical potential,
$\Delta=0$, the responses are
\begin{equation}
\begin{aligned}
\frac{\partial\ln G}{\partial\ln\Gamma}&=2,
&\qquad
\frac{\partial\ln G}{\partial\Delta}&=0,
\\
\frac{\partial S}{\partial\ln\Gamma}&=0,
&\qquad
\frac{\partial S}{\partial\Delta}&=-\frac{2}{eT_0}.
\end{aligned}
\label{eq:node_responses}
\end{equation}
Each observable responds to one perturbation
and is stationary with respect to the other.
In the full model with $\Gamma=0.25$ eV, doubling
the coupling increases the conductance by a
factor of $4.00$ and leaves $S=0$.
A level shift of only $1$ meV changes the
thermopower by $6.7\,\mu{\rm V/K}$ while changing
the conductance by $0.05\%$.

The large thermopower response does not mean
that thermopower captures most of the change
in the distribution.
At the node, $\phi_\Delta=2/y$ and
$\mathcal I_\Delta[p]=4/w^2$.
Since $L_{\rm e}=(21/5)L_{\rm WF}$, the resolved
fraction defined in Eq.~\eqref{eq:R12} is
\begin{equation}
R_\Delta^{(1)}=
\frac{1}{L_{\rm e}\mathcal I_\Delta[p]}
\left(\frac{\partial S}{\partial\Delta}\right)^2
=\frac{L_{\rm WF}}{L_{\rm e}}
=\frac{5}{21}.
\label{eq:node_fraction}
\end{equation}
The full model gives $0.2386$, close to
$5/21\simeq0.2381$.
Thus, the same enhancement of the energy variance
that violates the Wiedemann--Franz law limits
the fraction of the spectral change visible
to thermopower.
Because $\phi_\Delta$ is odd in energy at the
node, its quadratic projection vanishes and
$R_\Delta^{(2)}=R_\Delta^{(1)}$.
The remaining $16/21$ of the information is
hidden from conductance, thermopower, and
electronic thermal conductance to first order.

The comparison with point A illustrates that the
magnitude of a response and the fraction of the
information that it resolves are distinct.
At A, thermopower changes by only
$3.37$ nV/K per unit change in $\ln\Gamma$,
yet it resolves $90.4\%$ of the small change
in the distribution.
At the node, thermopower responds strongly to
a level shift but resolves less than one quarter
of the change that the shift produces.

The complementary roles of the two observables
depend on alignment.
As the node moves away from the chemical
potential, the thermopower response to a level
shift weakens, vanishing at $\Delta\simeq w$,
where $|S|$ reaches its maximum of approximately
$157\,\mu{\rm V/K}$.
There, a $1$ meV shift changes the conductance
by $2.1\%$ and leaves thermopower unchanged to
first order.
The insensitivity of thermopower to coupling,
by contrast, persists.
Doubling the coupling from $0.25$ to $0.50$ eV
changes $S$ by less than $0.01\,\mu{\rm V/K}$
for alignments up to $0.2$ eV from the node,
while the conductance increases by a factor
of $4.00$.

\subsection{Low-temperature limit}
\label{app:lowT}

When transmission is nonzero at the chemical
potential and varies smoothly across the
thermal window, a Sommerfeld expansion of
the transport moments gives the familiar
Mott relation\cite{jonson1980mott,lunde2005mott}
\begin{equation}
S=
-\frac{\pi^2k_B^2T_0}{3e}
\left.
\frac{\partial\ln\trans}{\partial E}
\right|_{E=\mu}
+\mathcal O(T_0^3).
\label{eq:mott}
\end{equation}
When the fractional spectral response is
also smooth across the thermal window,
the corresponding expansions of
Eqs.~\eqref{eq:g} and~\eqref{eq:dS_general}
give
\begin{equation}
\begin{aligned}
\frac{\partial\ln G}{\partial X}
&=
\phi_X(\mu)+\mathcal O(T_0^2),
\\
\frac{\partial S}{\partial X}
&=
-\frac{\pi^2k_B^2T_0}{3e}
\left.
\frac{\partial\phi_X}{\partial E}
\right|_{E=\mu}
+\mathcal O(T_0^3).
\end{aligned}
\label{eq:generalized_mott}
\end{equation}
The second expression is the parameter
derivative of the Mott relation.
To lowest order in temperature, thermopower
depends on the logarithmic energy slope of
transmission, while its sensitivity depends
on how that slope changes with the junction
parameter.

\section{Model junctions}
\label{app:junctions}

\subsection{Frontier-transition model and its coupling response}
\label{app:model}

Here we collect the steps leading from the molecular Dyson
equation to the transmissions of the nodal and anodal
junctions, Eqs.~\eqref{eq:Tsame} and~\eqref{eq:Topp}, and to
their response to electrode coupling.
In the elastic cotunneling regime the correction
$\Delta\Sigma_{\rm C}^r$ in Eq.~\eqref{eq:frontier_embedded} is
neglected, so that in the wide-band limit the junction Green
function is
\begin{equation}
\myG=
\left[
\myG_{\rm mol}^{-1}
+\frac{i}{2}\left(\bm{\Gamma}_L+\bm{\Gamma}_R\right)
\right]^{-1};
\label{eq:app_embedded}
\end{equation}
the electrodes thereby broaden the molecular transitions,
whereas intramolecular correlations enter only through
$\myG_{\rm mol}$.

Retaining the frontier electron-removal and electron-addition
transitions at $\varepsilon_\pm=\mu_0\pm t$,
Eq.~\eqref{eq:frontier_projection}, we require the
spectral-weight matrices only in the space of the two effective
contact orbitals.
For equal spectral weights and transition amplitudes of
opposite parity with respect to these orbitals,
\begin{equation}
C_\mp=\frac{1}{2}
\begin{pmatrix}
1 & \pm1\\
\pm1 & 1
\end{pmatrix},
\label{eq:app_weights}
\end{equation}
where a common factor has been absorbed into the electrode
coupling $\Gamma$.
With $x=E-\mu_0$, Eq.~\eqref{eq:frontier_projection} then gives
\begin{equation}
\myG_{\rm mol}=
\frac{1}{x^2-t^2}
\begin{pmatrix}
x & -t\\
-t & x
\end{pmatrix},
\qquad
\myG_{\rm mol}^{-1}=
\begin{pmatrix}
x & t\\
t & x
\end{pmatrix}.
\label{eq:app_Gmol}
\end{equation}
The two transitions thus act as an effective two-level system
in which the contact orbitals are coupled by $t$.
The diagonal element of
$\myG_{\rm mol}$ vanishes at midgap, where the two transitions
contribute with opposite sign, whereas the off-diagonal element
does not; the interference structure of the junction is
therefore determined by the orbitals to which the electrodes
couple.

In the nodal junction both electrodes couple to orbital 1,
$\bm{\Gamma}_L=\bm{\Gamma}_R=\Gamma|1\rangle\langle1|$, and
Eq.~\eqref{eq:app_embedded} gives
\begin{equation}
[\myG]_{11}=\frac{x}{x(x+i\Gamma)-t^2},
\end{equation}
so that $\trans_{\rm n}=\Gamma^2|[\myG]_{11}|^2$ is
Eq.~\eqref{eq:Tsame}; the node at $x=0$ persists for any
coupling.
In the anodal junction
$\bm{\Gamma}_L=\Gamma|1\rangle\langle1|$ and
$\bm{\Gamma}_R=\Gamma|2\rangle\langle2|$, for which
\begin{equation}
[\myG]_{12}=\frac{-t}{(x+i\Gamma/2)^2-t^2},
\end{equation}
and $\trans_{\rm an}=\Gamma^2|[\myG]_{12}|^2$ is
Eq.~\eqref{eq:Topp}, which remains finite at midgap.

Varying both couplings together, with
$\partial_{\ln\Gamma}=\Gamma\partial_\Gamma$, the fractional
spectral responses of the nodal and anodal junctions are
\begin{align}
\phi_{\ln\Gamma}^{({\rm n})}
&=2(1-\trans_{\rm n}),
\label{eq:same_phi_exact}\\
\phi_{\ln\Gamma}^{({\rm an})}
&=2-\trans_{\rm an}
\frac{x^2+t^2+\Gamma^2/4}{t^2}.
\label{eq:anodal_phi_exact}
\end{align}
The term subtracted in each is nonnegative, so that
$\phi_{\ln\Gamma}\leq2$ in both junctions; moreover, for $\Gamma\ll t$ it is small away from the
resonances, where
$\phi_{\ln\Gamma}$ is therefore nearly independent of energy.
Since the response of $\ln G$ is the mean of
$\phi_{\ln\Gamma}$ over the transport-energy distribution,
whereas the response of $S$ is proportional to its covariance
with energy, the conductance of an off-resonant junction scales
nearly as $\Gamma^2$ while its thermopower is left nearly
unchanged, with or without a node.
For the nodal junction, the score is
\begin{equation}
\frac{\partial\ln p}{\partial\ln\Gamma}
=
-2\left(
\trans_{\rm n}-\langle\trans_{\rm n}\rangle_p
\right).
\label{eq:nodal_score}
\end{equation}
Its variance gives Eq.~\eqref{eq:nodal_bound}.

\subsection{Common rank-one contacts}
\label{app:rankone}

Let both contacts act on the same normalized orbital $|v_c\rangle$, with strengths $a\Gamma,b\Gamma>0$ at fixed $a,b$. Take the uncoupled retarded propagator projected onto this orbital to be a real scalar $q_c(E)$ away from isolated poles, independent of $\Gamma$. With purely imaginary wide-band electrode self-energies and no other absorption, Dyson resummation gives
\begin{equation}
\trans=\frac{ab\Gamma^2 q_c^2}{1+(a+b)^2\Gamma^2q_c^2/4},
\quad \trans_{\max}=\frac{4ab}{(a+b)^2}.
\end{equation}
With $u=\ln\Gamma$, this gives $\phi_u=2(1-\trans/\trans_{\max})$ and $B_u=2\sqrt{\Le}\,\sigma_{\trans}/\trans_{\max}$. Since $0\leq\phi_u\leq2$, Eq.~\eqref{eq:g} and $\partial_u\ln\kappa_e=\langle P_1^2\phi_u\rangle_p$ (Appendix~\ref{app:projections}) imply
\begin{equation}
0\leq \partial_u\ln G\leq2,\qquad 0\leq\partial_u\ln\kappa_e\leq2.
\end{equation}
Averaging $\phi_u^2\leq2\phi_u$ gives $\FI_u\leq(\partial_u\ln G)(2-\partial_u\ln G)$. Thus a conductance slope close to either endpoint constrains spectral reshaping without requiring a two-pole spectrum. The common contact projection is essential to this argument.

\section{Comparison with OPE3 measurements}
\label{app:ope3}

\subsection{Conductance per molecule}

For single-molecule junctions of para- and meta-linked
OPE3, Miao \emph{et al.}\cite{miao2018influence} reported
conductances of $1.2\times10^{-4}G_0$ and
$1.1\times10^{-5}G_0$ and thermopowers of $10.8\pm9.5$
and $20.9\pm15.4\,\mu{\rm V/K}$, respectively.
The ordering of $G$ and $S$ is the same as in the monolayer
measurements, but the thermopowers exhibit considerably
larger spreads.

Miao \emph{et al.}\cite{miao2018influence} estimated that
roughly 100 molecules contribute to transport in each
monolayer junction.
For $N$ identical molecules conducting in parallel, the
conductance is proportional to $N$, whereas the thermopower
is independent of $N$.
Taking $N=100$ for both monolayers, we obtain conductances
per molecule of $3.8\times10^{-4}G_0$ (para) and
$1.9\times10^{-5}G_0$ (meta).
In the comparisons below we match these conductances
exactly.
The uncertainties in the measured conductances and in the
number of molecules contributing to transport are thus
not included in the exclusion margins.

\subsection{Level alignment and electrode coupling}

Throughout, the level alignment is restricted to
$|\Delta|\leq1.1t$, as in Fig.~\ref{fig:joint_distribution}.
The two levels in our model are effective parameters.
Orbitals other than the HOMO and LUMO of OPE3 can
contribute appreciably to the off-resonant transmission.\cite{gunasekaran2020visualizing}
For a given level separation and choice of spectral weights, we
first fit the anodal model to the para measurement.
Off resonance, the measured thermopower determines the
level alignment almost independently of the coupling.
The conductance then determines the coupling
$\Gamma_{\rm para}$.
For equal spectral weights, varying $2t$ from 3.6 to
6.0 eV gives
$\Gamma_{\rm para}\simeq 0.03$--$0.04$ eV.
For each fit we use the interval
\begin{equation}
\Gamma_{\rm para}e^{-0.75}\leq\Gamma\leq
\Gamma_{\rm para}e^{0.75}
\label{eq:ope3_coupling_interval}
\end{equation}
for both junctions.
The use of a common interval assumes comparable couplings
of the two isomers to the electrodes.
Averaging over many molecules may reduce the effects of
variations in contact geometry from one molecule to the
next, but does not preclude a systematic difference in
coupling between the two monolayers.

\subsection{Para junction}

For each level alignment compatible with the para
conductance, we subtract the integrated bound and the
experimental uncertainty of $0.8\,\mu{\rm V/K}$ from
the absolute discrepancy in thermopower in
Eq.~\eqref{eq:bound_compatibility}.
The smallest remaining discrepancy is the margin by
which the nodal model is excluded.
For equal spectral weights and $2t=4.4$ eV the
margin is $13.5\,\mu{\rm V/K}$.
It decreases with increasing gap and with increasing
weight of the occupied level relative to the unoccupied
level.
Over the range $3.6\leq 2t\leq 6.0$ eV
the margin remains positive for occupied-to-unoccupied
weight ratios up to approximately 3:1.
At the largest gap and weight ratio the remaining margin
is smaller than $0.8\,\mu{\rm V/K}$, the experimental
uncertainty already included in the test.
The exclusion thus applies to nodal models
with comparable spectral weights.

\subsection{Meta junction}

We vary $\Delta$ and $\Gamma$ in the anodal model to find
the minimum conductance consistent with both the meta
thermopower, $22.5\pm1.1\,\mu{\rm V/K}$, and the coupling
interval in Eq.~\eqref{eq:ope3_coupling_interval}.
For equal weights and $2t=4.4$ eV, the smallest
conductance obtained in this way is at least 12 times
the measured conductance per molecule.
For gaps from 3.6 to 6.0 eV and
occupied-to-unoccupied weight ratios from 1:2 to
8:1, the calculated conductance remains at least
eight times the measured value, with
$\Gamma_{\rm para}$ refitted in each case.

Relaxing the restriction on $\Gamma$, we find that fitting
both monolayers requires couplings differing by a factor
of at least six.
The integrated bound rules out a change in coupling alone
as the origin of the thermopower difference.
Once the levels are allowed to shift, the exclusion follows
from the lower limit on the conductance for comparable
couplings.

The bound on changes in $S$ due to variations in $\Gamma$
does not extend to arbitrary changes in contact geometry.
For example, changes in the binding geometry in
gold--benzenediamine junctions can alter the shape of
the transmission spectrum near the Fermi energy.\cite{quek2011thermopower}
Equation~\eqref{eq:finite_coupling_bound} must then be
evaluated with the fractional spectral response $\phi_X(E)$
appropriate to the change in geometry.

\subsection{Position of the node}

The difference in thermopower also provides an estimate of
the position of the node that makes no use of the sensitivity
bound.
Suppose that the transmission probabilities of the two
junctions are related by
$\trans_{\rm meta}(E)=A(E-E_0)^2\trans_{\rm para}(E)$
over the thermal window, where $A$ is independent of energy.
The common contribution to the logarithmic energy derivative
then cancels, and the Mott relation gives
\begin{equation}
S_{\rm meta}-S_{\rm para}
\simeq \frac{2\pi^2 k_B^2 T_0}{3e(E_0-\mu)}.
\label{eq:ope3_node_estimate}
\end{equation}
The measured difference of $14.5\pm1.4\,\mu{\rm V/K}$
places the node $1.0\pm0.1$ eV above the Fermi
energy.
This estimate is not independent of the model of
Fig.~\ref{fig:joint_distribution}: the level separation
$2t=4.4$ eV was chosen so that the nodal model reproduces
the meta thermopower within experimental uncertainty, which places its node, with
$\Delta\simeq-1.02$ eV, at nearly the same energy.
For comparison, Miao \emph{et al.}\cite{miao2018influence}
obtained 1.3 eV from a first-principles
calculation of the transmission spectrum.

\subsection{Electrochemical gating}

Electrochemical gating measurements on single-molecule
junctions of the corresponding methyl sulfide-terminated
OPE3 derivatives are also consistent with a transmission node
in the meta junction alone.\cite{fan2026electrochemical}
Upon gating, the conductance of the meta isomer varied by
more than two orders of magnitude, while that of the para
isomer varied by a factor of approximately three.
Both the anchoring groups and the ionic-liquid environment
differ from those of the monolayer junctions considered
in Sec.~\ref{sec:discrimination}, precluding a direct
quantitative comparison.

\bibliography{refs_paperA}
\end{document}